\documentclass[conference]{IEEEtran}
\IEEEoverridecommandlockouts
\usepackage{cite}
\usepackage{amsmath,amssymb,amsfonts}
\usepackage{graphicx}
\usepackage{textcomp}
\usepackage{xcolor}
\usepackage{amsfonts}
\usepackage{bm}
\usepackage{comment}
\usepackage{booktabs}
\usepackage{algorithm}
\usepackage{multirow,bm,bbm,array,setspace}
\usepackage{textcomp}
\usepackage{psfrag}
\usepackage{pstricks,enumerate}
\usepackage{bbm,subfigure}
\usepackage{dblfloatfix}

\usepackage{algorithm,algpseudocode}

\usepackage{array}

\makeatletter
\newcommand{\distas}[1]{\mathbin{\overset{#1}{\kern\z@\sim}}}%
\newsavebox{\mybox}\newsavebox{\mysim}
\newcommand{\distras}[1]{%
  \savebox{\mybox}{\hbox{\kern1pt$\scriptstyle#1$\kern1pt}}%
  \savebox{\mysim}{\hbox{$\sim$}}%
  \mathbin{\overset{#1}{\kern\z@\resizebox{\wd\mybox}{\ht\mysim}{$\sim$}}}%
}
\makeatother
\ifCLASSINFOpdf
\else
\fi

\newcommand{\bW}{\bm{W}}

\newcommand{\bS}{\bm{S}}
\newcommand{\bN}{\bm{N}}

\newcommand{\bI}{\bm{I}}
\newcommand{\bT}{\bm{T}}

\newcommand{\bV}{\bm V}

\newcommand{\bU}{\bm U}
\newcommand{\bY}{\bm{Y}}

\newcommand{\bA}{\bm{A}}

\newcommand{\bB}{\bm{B}}
\newcommand{\bG}{\bm{G}}
\newcommand{\bM}{\bm{M}}
\newcommand{\bF}{\bm{F}}
\newcommand{\bE}{\bm{E}}
\newcommand{\bX}{\bm{X}}

\newcommand{\hh}{\mathrm{H}}

\newtheorem{proposition}{Proposition}

\begin{document}

\title{
Enhanced Fractional Programming for Beamforming and Its Connection to Legendre Transform

\author{
    Kaiming Shen\\
    The Chinese University of Hong Kong (Shenzhen), China\\
    E-mail: shenkaiming@cuhk.edu.cn
}
}

\maketitle
\begin{abstract}
Fractional programming (FP) is a popular optimization tool for multiple-input multiple-output (MIMO) beamforming, since the rate expression involves a matrix ratio nested within a log-det function. The FP framework first moves the matrix ratio out of the log-det via the Lagrangian dual transform and then decouples its numerator and denominator via the quadratic transform, with each transform introducing a set of auxiliary variables. Previous works typically treat the beamforming variables and the two sets of auxiliary variables as three separate blocks, optimizing one block at a time. We show that the auxiliary variables introduced by the Lagrangian dual transform can be jointly optimized with either of the other two blocks in closed form. This observation leads to an enhanced FP method that constructs a tighter lower-bound surrogate of the weighted-sum-rate objective than the conventional FP method. Furthermore, we connect it to the Legendre transform, thereby providing a convex-analytic interpretation of the FP auxiliary variables.
\end{abstract}

\section{Introduction}

Fractional programming (FP) for multiple-input multiple-output (MIMO) beamforming is based on two main techniques: (i) the \emph{Lagrangian dual transform} \cite{shen2018fractional2}, which moves the matrix ratio out of the log-det function; (ii) the \emph{quadratic transform} \cite{shen2018fractional1}, which decouples the numerator and denominator of the matrix ratio. Specifically, let $\bA$ and $\bB$ denote two matrix-valued functions of the beamforming variable $\bV$. The rate expression
$$
\log\Bigl|\bI+\bA^\hh\bB^{-1}\bA\Bigr|
$$
can be recast as the maximum of
\begin{multline*}
\log\bigl|\bI+\bm{\Gamma}\bigr| - \operatorname{Tr}(\bm\Gamma) + 2\operatorname{Re}\Bigl\{\operatorname{Tr}\Bigl((\bI+\bm\Gamma)^{\frac12}\bA^\hh\bY\Bigr)\Bigr\}\\
-\operatorname{Tr}\Bigl(\bY^\hh\bigl(\bA\bA^\hh+\bB\bigr)\bY\Bigr)
\end{multline*}
over the auxiliary variables $\bm\Gamma$ and $\bY$. Here and throughout, $\bI$ denotes the identity matrix, $(\cdot)^{\mathrm{H}}$ the conjugate transpose, $(\cdot)^{\frac12}$ the principal square root, and $\mathrm{Re}\{\cdot\}$ the real part.

Existing FP methods typically treat the beamforming variables and the two sets of auxiliary variables as three separate blocks and update them in turn, i.e.,
\begin{align*}
\cdots\rightarrow\bV\rightarrow\bY\rightarrow\bm\Gamma\rightarrow\cdots 
\end{align*}
The key observation of this paper is that the auxiliary variable $\bm\Gamma$ introduced by the Lagrangian dual transform can be jointly optimized with either $\bV$ or $\bY$ in closed form, i.e.,
\begin{align*}
\cdots\rightarrow(\bV,\bm\Gamma)\rightarrow(\bY,\bm\Gamma)\rightarrow\cdots 
\end{align*}
Furthermore, $\bm\Gamma$ can be eliminated from the iteration, so the enhanced FP method via joint optimization reduces to the iteration between $\bV$ and $\bY$ alone.

Although the FP framework has been applied extensively in the area of communications \cite{YaFeng_survey,shen_SPM}, progress on the underlying optimization techniques has been relatively limited, with notable advances appearing only in recent years. Because the essence of the Lagrangian dual transform and the quadratic transform is to construct a lower-bound surrogate of the weighted-sum-rate objective, one line of recent works seeks tighter surrogates: \cite{Caire_FP} replaces the Lagrangian dual transform by a reciprocal-inversion transform, while \cite{ZP_ICASSP2026} replaces it by an exact integral relation between the rate and the regularized mean-squared error. Another line of works aims to reduce the computational complexity of the FP iteration: \cite{Shi_rethink_2023} reduces the dimensionality of channel matrix, \cite{ZP_MM+} modifies the quadratic transform to avoid repeated inversions of large matrices, and \cite{ZL_ICASSP2023,shen_JSAC2024_momentum} accelerate the iterations via extrapolation. Unlike the aforementioned works, this paper retains the classical reformulation obtained from the Lagrangian dual transform and the quadratic transform; our contribution lies in how the reformulated problem is solved.

Moreover, as inspired by \cite{Khan_FP}, from a convex-analysis viewpoint, the enhanced FP method is connected to the Legendre transform and the Fenchel-Moreau theorem \cite{Rockafellar_convex_analysis}. More specifically, the enhanced FP generalizes the interference-conjugate transform (ICT) \cite{Khan_FP} from multiple-input single-output (MISO) beamforming to the MIMO case. Since the ICT provides the tightest minorization-maximization (MM) surrogate for the weighted-sum-rate objective function under a particular model, the enhanced FP inherits this surrogate tightness; it provides a surrogate tighter than those known surrogates \cite{shen2018fractional1,Caire_FP,ZP_ICASSP2026} for the MIMO beamforming problem.



\section{Beamforming Problem}

Consider a downlink MIMO network in which $K$ users are distributed across $L$ cells. The users are indexed by $k$ or $j\in\{1,\ldots,K\}$, while the cells and their base stations (BSs) are indexed by $\ell\in\{1,\ldots,L\}$. Each BS is equipped with $d$ antennas, and each user with $r$ antennas. Let $\bG_{k,\ell}\in\mathbb C^{r\times d}$ denote the channel matrix from BS $\ell$ to user $k$, and let $\ell_k\in\{1,\ldots,L\}$ denote the index of the BS serving user $k$. Moreover, let $\bV_{k}\in\mathbb C^{d\times r}$ denote the transmit beamforming matrix for user $k$, and $\bN_k\in\mathbb H^{r}_{++}$ the positive definite noise covariance matrix at user $k$. The achievable rate of user $k$ is given by
\begin{align}
\label{data rate}
    R_k = \log\Bigl|\bI_r+\bV^\hh_k\bG^\hh_{k,\ell_k}\bB^{-1}_k\bG_{k,\ell_k}\bV_k\Bigr|,
\end{align}
where the interference-plus-noise covariance matrix $\bB_k$ is
\begin{align}
\bB_k = \bN_k + \sum_{j=1,j\ne k}^K\bG_{k,\ell_j}\bV_j\bV_j^\hh\bG^\hh_{k,\ell_j}.
\end{align}
Each user $k$ is assigned a positive rate weight $w_k$ reflecting its priority. We optimize the beamforming matrices $\{\bV_k\}$ in order to maximize the weighted sum rate across all cells, i.e.,
\begin{subequations}
\label{orig prob}
\begin{align}
\underset{\{\bV_k\}}{\text{maximize}} &\quad\, \sum^K_{k=1}w_kR_k\\
\text{subject to}&\quad \sum_{k\in\mathcal K_\ell}\|\bV_k\|^2_{\mathrm F}\le P,\quad\forall \ell=1,\ldots,L,
\end{align}
\end{subequations}
where $\|\cdot\|_{\mathrm{F}}$ denotes the Frobenius norm, $P>0$ is the per-cell power constraint, and
\begin{align}
    \mathcal K_\ell = \{k:\ell_k = \ell\}\subseteq\{1,\ldots,K\}
\end{align}
denotes the set of users associated with BS $\ell$.

\section{Conventional Fractional Programming}
\label{sec:conventional FP}

By the FP framework, we recast problem \eqref{orig prob} into
\begin{subequations}
\label{FP prob 2}
\begin{align}
\underset{\{\bm\Gamma_k,\bV_k,\bY_k\}}{\text{maximize}} &\quad\, \sum^K_{k=1}w_kQ_k\\
\text{subject to}&\quad \sum_{k\in\mathcal K_\ell}\|\bV_k\|^2_{\mathrm F}\le P,\;\;\forall \ell=1,\ldots,L\\
&\quad\;\bm\Gamma_k\in\mathbb H^r_{+},\;\;\forall k=1,\ldots,K\\
&\quad\;\bY_k\in\mathbb C^{r\times r},\;\;\forall k=1,\ldots,K,
\end{align}
\end{subequations}
where
\begin{multline}
Q_k = 2\operatorname{Re}\Bigl\{\operatorname{Tr}\Bigl((\bI_r+\bm\Gamma_k)^{\frac12}\bV^\hh_k\bG^\hh_{k,\ell_k}\bY_k\Bigr)\Bigr\} - \operatorname{Tr}(\bm\Gamma_k)\\
- \operatorname{Tr}(\bY^\hh_k\bE_k\bY_k) + \log\bigl|\bI_r+\bm\Gamma_k\bigr|.
\end{multline}
Here, $\bm\Gamma_k$ and $\bY_k$ are the auxiliary variables introduced for each user $k$ by the Lagrangian dual transform \cite{shen2018fractional2} and the quadratic transform \cite{shen2018fractional1}, respectively. For fixed $\{\bY_k,\bm\Gamma_k\}$, the optimal $\bV_k$ in \eqref{FP prob 2} is given by
\begin{align}
\label{FP:V}
\bV_k &= w_k\Bigl([\bF_k(\mu_{\ell_k})]^{-1}\bG^\hh_{k,\ell_k}\bY_k(\bI_r+\bm\Gamma_k)^{\frac12}\Bigr),
\end{align}
where
\begin{align}
\label{F}
\bF_k(\mu_{\ell_k}) = \mu_{\ell_k}\bI + \sum^K_{j=1}w_j\bG^\hh_{j,\ell_k}\bY_{j}\bY^\hh_j\bG_{j,\ell_k},
\end{align}
and $\mu_{\ell_k}\ge0$ is the Lagrange multiplier for the power constraint on BS $\ell_k$. For each $\ell=1,\ldots,L$, the optimal $\mu_\ell$ is
\begin{align}
\label{opt mu}
\mu_\ell = \inf\Biggl\{\mu_{\ell}\ge0:\sum_{k\in\mathcal K_\ell}\|\bV_k\|^2_{\mathrm F}\le P\Biggr\}.
\end{align}
For fixed $\{\bm\Gamma_k,\bV_k\}$, the optimal update of $\bY_k$ is given by
\begin{align}
\label{FP:Y}
\bY_k &= \bE_k^{-1}\bG_{k,\ell_k}\bV_k(\bI_r+\bm\Gamma_k)^{\frac12},
\end{align}
where
\begin{align}
\label{E}
\bE_k = \bN_k + \sum_{j=1}^K\bG_{k,\ell_j}\bV_j\bV_j^\hh\bG^\hh_{k,\ell_j}.
\end{align}
For fixed $\{\bY_k,\bV_k\}$, each $\bm\Gamma_k$ is updated as
\begin{align}
\label{FP:Gamma}
\bm\Gamma_k &= \bV^\hh_k\bG^\hh_{k,\ell_k}\bB^{-1}_k\bG_{k,\ell_k}\bV_k.
\end{align}
Iterating the three updates \eqref{FP:V}, \eqref{FP:Y}, and \eqref{FP:Gamma} gives the conventional FP method for beamforming, which guarantees monotonic convergence to a stationary point of \eqref{orig prob}.

\section{Enhanced Fractional Programming}
\label{sec:enhanced}

We now address the FP reformulation \eqref{FP prob 2} in a different way. First, since $\bV_k$ in \eqref{FP:V} depends on $\bm\Gamma_k$, substituting it into \eqref{FP prob 2} eliminates $\bV_k$ and reduces the problem to the following subproblem for optimizing $\bm\Gamma_k$ with $\{\bY_k\}$ fixed:
\begin{align}
&\underset{\bm\Gamma_k\succeq\bm0}{\text{maximize}} \;\; w_k\!\operatorname{Tr}\Bigl((\bI_r+\bm\Gamma_k)\bY^\hh_k\bG_{k,\ell_k}[\bF_k(\mu_{\ell_k})]^{-1}\bG^\hh_{k,\ell_k}\bY_k\Bigr)\notag\\
&\qquad\qquad\qquad\qquad\qquad+\log\bigl|\bI_r+\bm\Gamma_k\bigr|-\operatorname{Tr}(\bm\Gamma_k).
\label{joint prob:V}
\end{align}
Solving the above subproblem gives
\begin{equation}
\label{enhanced FP:Gamma}
\bm\Gamma_k = \bigl(\bI_r-w_k\bY^\hh_k\bG_{k,\ell_k}[\bF_k(\mu_{\ell_k})]^{-1}\bG^\hh_{k,\ell_k}\bY_k\bigr)^{-1} - \bI_r.
\end{equation}
Substituting \eqref{enhanced FP:Gamma} back into \eqref{FP:V} then gives
\begin{multline}
\label{enhanced FP:V}
\bV_k = w_k[\bF_k(\mu_{\ell_k})]^{-1}\bG^\hh_{k,\ell_k}\bY_k\\
\Bigl(\bI_r-w_k\bY^\hh_k\bG_{k,\ell_k}\bF_k^{-1}\bG^\hh_{k,\ell_k}\bY_k\Bigr)^{-\frac12},
\end{multline}
where the Lagrange multiplier $\mu_\ell$ is still determined by \eqref{opt mu}. For each $k$, the pair $\{\bm\Gamma_k,\bV_k\}$ given by \eqref{enhanced FP:Gamma} and \eqref{enhanced FP:V} are jointly optimal for problem \eqref{FP prob 2} with $\{\bY_k\}$ fixed.

The joint optimization of $\{\bm\Gamma_k,\bY_k\}$ for fixed $\{\bV_k\}$ proceeds similarly. Since $\bY_k$ in \eqref{FP:Y} depends on $\bm\Gamma_k$, substituting it into \eqref{FP prob 2} eliminates $\bY_k$ and yields the following subproblem for $\bm\Gamma_k$:
\begin{multline}
\label{joint prob:Y}
\underset{\bm\Gamma_k\succeq\bm0}{\text{maximize}} \quad\, \operatorname{Tr}\Bigl((\bI_r+\bm\Gamma_k)\bV^\hh_k\bG^\hh_{k,\ell_k}\bE_k^{-1}\bG_{k,\ell_k}\bV_k\Bigr)\\
+\log\bigl|\bI_r+\bm\Gamma_k\bigr|-\operatorname{Tr}(\bm\Gamma_k).
\end{multline}
The optimal solution for each $\bm\Gamma_k$ remains the same as in \eqref{FP:Gamma}; substituting it into \eqref{FP:Y} gives
\begin{align}
\label{enhanced FP:Y}
\bY_k = \bE_k^{-1}\bG_{k,\ell_k}\bV_k\bigl(\bI_r+\bV^\hh_k\bG^\hh_{k,\ell_k}\bB^{-1}_k\bG_{k,\ell_k}\bV_k\bigr)^{\frac12}.
\end{align}
The pair $\{\bm\Gamma_k,\bY_k\}$ given by \eqref{FP:Gamma} and \eqref{enhanced FP:Y} are jointly optimal for \eqref{FP prob 2} with $\{\bV_k\}$ fixed.

It is worth pointing out that the above joint optimization paradigm does not carry over to the WMMSE algorithm \cite{cioffi_WMMSE,Shi_WMMSE}, even though WMMSE can be obtained from FP.

\begin{algorithm}[t]
\small
\caption{Enhanced FP Method for Beamforming}
\label{alg:enhanced FP}
\begin{algorithmic}[1]
\State initialize $\{\bV_k\}$ to a feasible value
\Repeat
\State update each $\bY_k$ by \eqref{enhanced FP:Y}
\State update each $\bV_k$ by \eqref{enhanced FP:V}
\Until{convergence}
\end{algorithmic}
\end{algorithm}

\section{Further Simplification}
\label{sec:simplification}

Note that the auxiliary variables $\{\bm\Gamma_k\}$ do not appear in the optimal update \eqref{enhanced FP:V} for $\{\bV_k\}$ nor in the optimal update \eqref{enhanced FP:Y} for $\{\bY_k\}$. Since we are only interested in the beamforming variables $\{\bV_k\}$ at convergence, the block $\{\bm\Gamma_k\}$ can be completely removed from the iteration, as shown in Algorithm~\ref{alg:enhanced FP}.

\subsection{Corresponding Problem Reformulation}

We now show that eliminating $\{\bm\Gamma_k\}$ from \eqref{FP prob 2} yields an alternative reformulation of the beamforming problem \eqref{orig prob}. With $\{\bV_k,\bY_k\}$ held fixed, the subproblem for $\bm\Gamma_k$ in \eqref{FP prob 2} is
\begin{multline}
\label{simplified prob:1}
\underset{\bm\Gamma_k\succeq\bm0}{\text{maximize}} \quad\, 2\operatorname{Re}\Bigl\{\operatorname{Tr}\Bigl((\bI_r+\bm\Gamma_k)^{\frac12}\bV^\hh_k\bG^\hh_{k,\ell_k}\bY_k\Bigr)\Bigr\} - \operatorname{Tr}(\bm\Gamma_k)\\
+ \log\bigl|\bI_r+\bm\Gamma_k\bigr|.
\end{multline}
To lighten notation, we define
\begin{equation}
\label{def:S}
\bS_k = (\bI_r + \bm\Gamma_k)^{\frac12}
\end{equation}
and
\begin{equation}
\label{M_k}
\bM_k = \frac{\bV^\hh_k\bG^\hh_{k,\ell_k}\bY_k+\bY^\hh_k\bG_{k,\ell_k}\bV_k}{2},
\end{equation}
so that \eqref{simplified prob:1} can be rewritten as
\begin{align}
\label{simplified prob:2}
\underset{\bS_k\succeq\bI_r}{\text{maximize}} \quad\, 2\!\operatorname{Tr}\bigl(\bS_k\bM_k\bigr) - \operatorname{Tr}(\bS^2_k) + 2\log\bigl|\bS_k\bigr|.
\end{align}
By the spectral theorem, $\bM_k$ admits the eigendecomposition
\begin{equation}
\label{M_k eigendecomposition}
\bM_k = \bU_k
\begin{bmatrix}
    \lambda_{k1} & & \\
    & \ddots & \\
    & & \lambda_{kr}
\end{bmatrix}\bU^\hh_k,
\end{equation}
where $\bU_k\in\mathbb C^{r\times r}$ is unitary and each eigenvalue $\lambda_{ki}$ is real. Further, once $\{\bm\Gamma_k,\bV_k\}$ have been jointly optimized by \eqref{enhanced FP:Gamma} and \eqref{enhanced FP:V}, we obtain $\bM_k=\bm\Gamma_k(\bI_r+\bm\Gamma_k)^{-\frac12}$ and hence $\bM_k\succeq\bm0$. 
The same holds after $\{\bm\Gamma_k,\bY_k\}$ have been jointly optimized by \eqref{FP:Gamma} and \eqref{enhanced FP:Y}. Thus, all eigenvalues $\lambda_{ki}$ in \eqref{M_k eigendecomposition} are nonnegative at all subsequent iterates. Introducing
\begin{equation}
\label{def:T}
    \bT = \bU^\hh_k\bS_k\bU_k,
\end{equation}
problem \eqref{simplified prob:2} can be rewritten as
\begin{align}
\label{simplified prob:3}
\underset{\bT\succeq\bI_r}{\text{maximize}} \;\; \sum^r_{i=1}\Biggl(2\lambda_{ki}T_{ii} - T^2_{ii} - \sum_{j\ne i}|T_{ij}|^2\Biggr) + 2\log\bigl|\bT\bigr|,
\end{align}
where $T_{ij}$ is the $(i,j)$-th entry of $\bT$.
By Hadamard's inequality, $\log\bigl|\bT\bigr|\le\sum_i\log T_{ii}$, with equality if and only if $\bT$ is diagonal; a diagonal $\bT$ also drives the cross-term $- \sum_{i}\sum_{j\ne i}|T_{ij}|^2$ to zero. Thus, the optimal $\bT$ must be diagonal, and \eqref{simplified prob:3} can be partitioned into the following subproblems:
\begin{align}
\label{simplified prob:4}
\underset{T_{ii}\ge1}{\text{maximize}} \;\; 2\lambda_{ki}T_{ii} - T^2_{ii} + 2\log T_{ii},\quad i=1,\ldots,r.
\end{align}
Solving the above subproblem yields
\begin{align}
\label{sol T_ii}
T_{ii} = \max\biggl\{1,\frac{\lambda_{ki}+\sqrt{\lambda^2_{ki}+4}}{2}\biggr\}.
\end{align}
Combining \eqref{def:S}, \eqref{def:T}, and \eqref{sol T_ii} gives the optimal $\bm\Gamma_k$:
\begin{align}
\label{simplified optimal Gamma}
\bm\Gamma_k = \bU_k 
\begin{bmatrix}
    T_{11}^2 & & \\
    & \ddots & \\
    & & T_{rr}^2
\end{bmatrix}
\bU^\hh_k - \bI_r.
\end{align}
Substituting \eqref{sol T_ii} and \eqref{simplified optimal Gamma} back into problem \eqref{FP prob 2} eliminates the auxiliary block $\{\bm\Gamma_k\}$ and converts the beamforming problem \eqref{orig prob} to
\begin{subequations}
\label{simplified prob:5}
\begin{align}
\underset{\{\bV_k,\bY_k\}}{\text{maximize}} &\quad\, \sum^K_{k=1}w_k\Bigl[\phi(\bM_k)-\operatorname{Tr}\Bigl(\bY^\hh_k\bE_k\bY_k\Bigr)+r\Bigr]\\
\text{subject to}&\quad \sum_{k\in\mathcal K_\ell}\|\bV_k\|^2_{\mathrm F}\le P,\;\;\forall \ell=1,\ldots,L\\
&\quad\;\bY_k\in\mathbb C^{r\times r},\;\;\forall k=1,\ldots,K,
\end{align}
\end{subequations}
where 
\begin{align}
\label{phi}
\phi(\bM_k) = \sum^r_{i=1}\Bigl(2\lambda_{ki}h(\lambda_{ki}) - h^2(\lambda_{ki}) + 2\log h(\lambda_{ki})\Bigr)
\end{align}
and
\begin{align}
h(\lambda_{ki})=\max\biggl\{1,\frac{\lambda_{ki}+\sqrt{\lambda_{ki}^2+4}}{2}\biggr\}.
\end{align}
Optimizing $\{\bV_k\}$ and $\{\bY_k\}$ iteratively in \eqref{simplified prob:5} recovers Algorithm \ref{alg:enhanced FP}.

\subsection{A Lower-Bound Surrogate Perspective}

Consider a general objective function $f(\bX)$. In the MM framework \cite{sun2016majorization}, the conditional function $g(\bX|\hat\bX)$ is called a lower-bound surrogate of $f(\bX)$ if it satisfies the following two conditions:
\begin{align}
    g(\bX|\hat\bX)&\le f(\bX),\quad\forall \bX,\notag\\
    g(\hat\bX|\hat\bX) &= f(\hat\bX).
\end{align}
In the beamforming problem case, when the surrogate is constructed, the beamforming matrix $\bV_k$ that enters the updating formula \eqref{enhanced FP:Y} of $\bY_k$ plays the role of $\hat\bX$, while the beamforming matrix $\bV_k$ being optimized in the subsequent maximization step plays the role of $\bX$. Thus, the optimal update of $\bY_k$ in \eqref{enhanced FP:Y} can be regarded as a function $\mathcal Y_k(\hat\bX)$. Since $\bM_k$ in \eqref{M_k} depends on both $\bV_k$ and $\bY_k$, it can be regarded as a function $\mathcal{M}_k(\bX,\hat\bX)$, while $\bE_k$ in \eqref{E} depends on $\bV_k$ only and can be regarded as a function $\mathcal E_k(\bX)$. Consequently, the new objective in \eqref{simplified prob:5} amounts to the conditional function
\begin{multline}
\label{g_EFP}
g_{\rm EFP}(\bX|\hat\bX)=\sum^K_{k=1}w_k\Bigl[\phi\Bigl(\mathcal M_k(\bX,\hat\bX)\Bigr)\\
-\operatorname{Tr}\Bigl(\mathcal Y^\hh_k(\hat\bX)\mathcal E_k(\bX)\mathcal Y_k(\hat\bX)\Bigr)+r\Bigr].
\end{multline}
With the weighted-sum-rate objective of \eqref{orig prob} taken as $f(\bX)$, $g_{\rm EFP}(\bX|\hat\bX)$ is a lower-bound surrogate. 

From the MM perspective, the update of $\bV_k$ in \eqref{enhanced FP:V} corresponds to the \emph{maximization} step, i.e., optimizing $\bX$ for fixed $\hat\bX$, while the update of $\bY_k$ in \eqref{enhanced FP:Y} corresponds to the \emph{minorization} step, i.e., constructing a new surrogate.  Algorithm \ref{alg:enhanced FP} is therefore an MM iteration, and its convergence is guaranteed by the MM theory \cite{sun2016majorization}, as stated in the following proposition. 

\begin{proposition}
Algorithm \ref{alg:enhanced FP} converges to a stationary point of the beamforming problem \eqref{orig prob}, with the weighted sum rate nondecreasing after each iteration.
\end{proposition}

The merits of Algorithm \ref{alg:enhanced FP} over the conventional FP method in Section \ref{sec:conventional FP} can be seen in two respects. First, thanks to the joint optimization, the set of stationary points to which Algorithm \ref{alg:enhanced FP} converges is smaller than that of the conventional FP method; this allows Algorithm \ref{alg:enhanced FP} to escape some local optima at which the conventional FP gets stuck. Second, it can be shown that
\begin{equation}
g(\bX|\hat\bX) \le g_{\rm EFP}(\bX|\hat\bX) \le f(\bX)
\end{equation}
holds for any feasible $(\bX,\hat\bX)$, where $g(\bX|\hat\bX)$ denotes any other lower-bound surrogate obtained in \cite{shen2018fractional1,Caire_FP,ZP_ICASSP2026}. Thus, the enhanced FP provides a tighter lower bound on the weighted-sum-rate objective.


\section{Connection to Legendre Transform}
\label{sec:Legendre transform}

\subsection{Preliminaries}
\label{subsec:Legendre preliminaries}

The following idea of treating the denominator matrix as an independent variable is inspired by the interference-conjugate transform \cite{Khan_FP}. Let $\bX\in\mathbb H^{r}_{++}$ and consider the log-det function
\begin{align}
f(\bX) = \log\bigl|\bI_r+\bA\bX^{-1}\bigr|,
\end{align}
where $\bA\in\mathbb H^{r}_{+}$ is a given matrix. The Legendre transform \cite{Rockafellar_convex_analysis} of $f(\bX)$ is given by
\begin{align}
\label{Legendre:1}
f^{*}(\bX^{*}) = \sup_{\bX\succ\bm0}\Bigl\{\langle\bX^{*},\bX\rangle-f(\bX)\Bigr\},
\end{align}
where the Hermitian $\bX^{*}\in\mathbb H^r$ is the conjugate variable, and $\langle\mathbf{A},\mathbf{B}\rangle=\mathrm{Tr}(\mathbf{A}^{\mathrm{H}}\mathbf{B})$ denotes the Frobenius inner product. Applying the Legendre transform a second time gives
\begin{align}
\label{Legendre:2}
f^{{*}{*}}(\bX^{**}) = \sup_{\bX^{*}\in\mathbb H^r}\Bigl\{\langle\bX^{**},\bX^{*}\rangle-f^{*}(\bX^{*})\Bigr\},
\end{align}
where $\bX^{**}$ is the conjugate variable with respect to $\bX^*$. 

If $\bX^*$ processes a positive eigenvalue, then $\langle\bX^{*},\bX\rangle$ grows unbounded as $\bX$ is scaled up in the corresponding eigendirection, whereas $f(\bX)$ remains bounded; hence $f^*(\bX^*)=+\infty$, and the objective in \eqref{Legendre:2} tends to $-\infty$ at such an $\bX^*$. The supremum in \eqref{Legendre:2} can therefore be taken over the negative semidefinite cone, i.e.,
\begin{align}
\label{Legendre negative cone}
f^{**}(\bX^{**}) = \sup_{\bX^*\preceq\,\bm0}\Bigl\{\langle\bX^{**},\bX^*\rangle-f^*(\bX^*)\Bigr\}.
\end{align}
Moreover, since $f(\bX)$ is convex, proper, and continuous on its domain $\bX\succ\bm0$, the Fenchel-Moreau theorem \cite{Rockafellar_convex_analysis} gives
\begin{align}
\label{biconjugacy}
f^{{*}{*}}(\bX) = f(\bX),\quad \forall \bX\succ\bm0.
\end{align}

\begin{figure*}[t]
  \centering
  \subfigure[$d=4$]{\label{fig:sub_a}
    \includegraphics[width=0.32\textwidth]{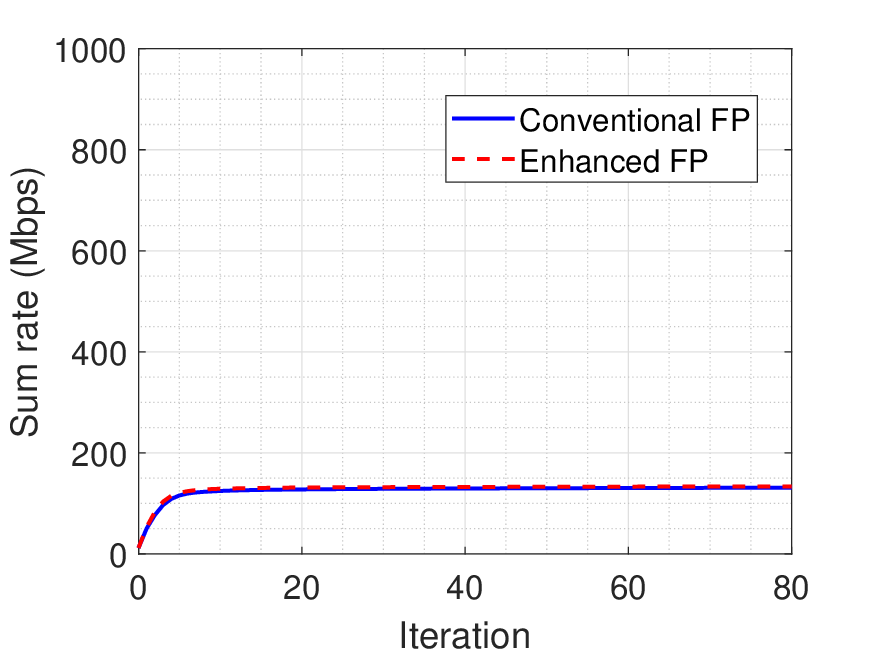}}
  \subfigure[$d=32$]{\label{fig:sub_a}
    \includegraphics[width=0.32\textwidth]{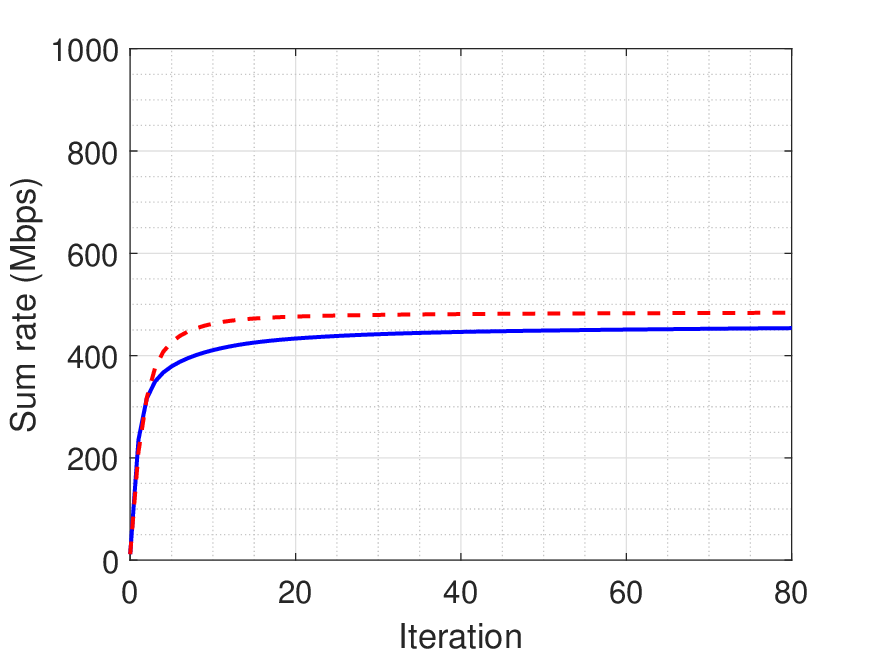}}
  \subfigure[$d=128$]{\label{fig:sub_c}
    \includegraphics[width=0.32\textwidth]{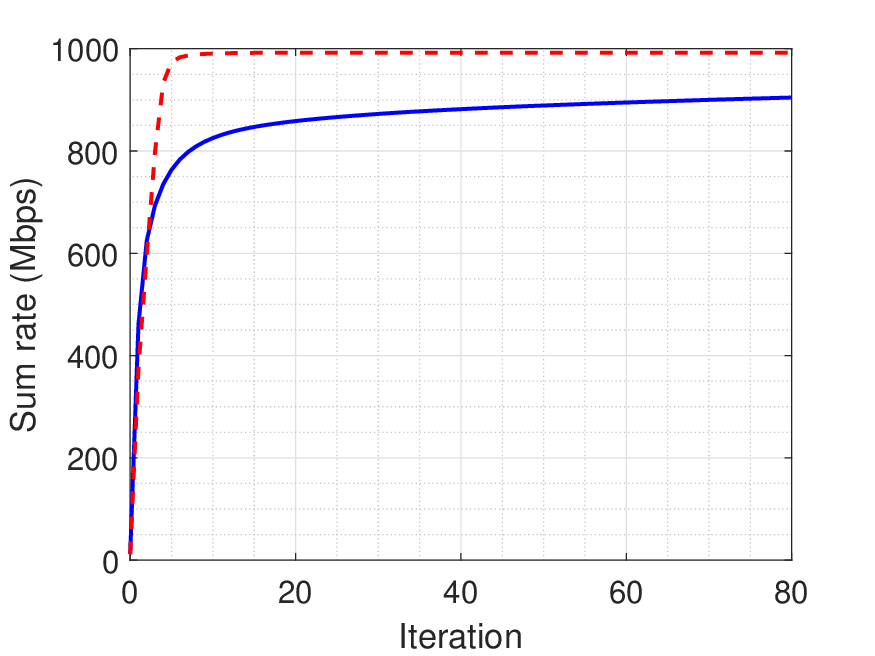}}
  \caption{Average sum-rate convergence of conventional FP and enhanced FP for $r=2$ and $d\in\{4,32,128\}$.}
  \label{fig:different d}
\end{figure*}

\subsection{From Legendre Transform to Enhanced FP}

By Sylvester's determinant identity, the rate expression $R_k$ in \eqref{data rate} can be rewritten as the log-det function 
\begin{align}
\label{f_k}
f_k(\bB_k) = \log\bigl|\bI_r+\bA_k\bB^{-1}_k\bigr|,
\end{align}
where 
\begin{align}
\bA_k = \bG_{k,\ell_k}\bV_k\bV^\hh_k\bG^\hh_{k,\ell_k}.
\end{align}
The Legendre transform of $f_k(\bB_k)$ in \eqref{f_k} is
\begin{align}
\label{R:Legendre:1}
f^{*}_k(\bB^{*}_k) = \sup_{\bB_k\succ\bm0}\Bigl\{\langle\bB_k^{*},\bB_k\rangle-f_k(\bB_k)\Bigr\}.
\end{align}
By the argument leading to \eqref{Legendre negative cone}, the supremum is attained at a negative semidefinite $\bB^{*}_k$, which admits a nonunique square factorization
\begin{align}
\label{square factorization}
\bB^*_k = -\widetilde\bY_k\widetilde\bY_k^\hh,
\end{align}
where $\widetilde\bY_k\in\mathbb C^{r\times r}$. The tilde notation foreshadows the connection with the FP auxiliary variable $\bY_k$.

We now evaluate $f^{*}_k(\bB^{*}_k)$. First, let us assume that $\bA_k\succ\bm0$ and $\widetilde\bY_k$ is nonsingular. In this case, the supremum in \eqref{R:Legendre:1} is attained at
\begin{equation}
\label{opt B_k}
\bB_k
=
\bA_k^{\frac12}
\left[
\left(
\left(
\bA_k^{\frac12}\widetilde Y_k\widetilde \bY_k^\hh\bA_k^{\frac12}
\right)^{-1}
+\frac{1}{4}\bI_r
\right)^{\frac12}
-\frac{1}{2}\bI_r
\right]
\bA_k^{\frac12},
\end{equation}
which follows from the first-order condition
\begin{align}
\label{B_k:first order}
-\widetilde\bY_k\widetilde\bY_k^\hh+\bB^{-1}_k - (\bA_k+\bB_k)^{-1} = \bm0.
\end{align}
Substituting \eqref{square factorization} and \eqref{opt B_k} into \eqref{R:Legendre:1}
gives
\begin{align}
&f^{*}_k(-\widetilde\bY_k\widetilde\bY_k^\hh) = \notag\\
&-\log\biggl|\bI_r+\frac{\bigl((\widetilde\bY^\hh_k\bA_k\widetilde\bY_k)^2+4\widetilde\bY^\hh_k\bA_k\widetilde\bY_k\bigr)^{\frac12}+\widetilde\bY^\hh_k\bA_k\widetilde\bY_k}{2}\biggr|\notag\\
&-\frac{1}{2}\!\operatorname{Tr}\Bigl[\bigl((\widetilde\bY^\hh_k\bA_k\widetilde\bY_k)^2+4\widetilde\bY^\hh_k\bA_k\widetilde\bY_k\bigr)^{\frac12}-\widetilde\bY^\hh_k\bA_k\widetilde\bY_k\Bigr].
\label{f*_k}
\end{align}
When $\bA_k$ is only positive semidefinite, or $\widetilde \bY_k$ is singular, the matrix $\bA_k^{\frac12}\widetilde Y_k\widetilde \bY_k^\hh\bA_k^{\frac12}$ in \eqref{opt B_k} may be singular, and the first-order condition \eqref{B_k:first order} may then have no solution for $\bB_k$. Nevertheless, this difficulty can be overcome by regularization: 
\begin{align}
\bA_k^{(\epsilon)} = \bA_k + \epsilon\bI_r,\quad
\widetilde\bY_k^{(\epsilon)} = \widetilde\bY_k + \epsilon\bI_r.
\end{align}
By the continuity of $f^{*}_k$, the expression for the Legendre transform in \eqref{f*_k} remains valid. Next, by the Fenchel-Moreau theorem \eqref{biconjugacy}, the original objective $f_k(\bB_k)$ can be recovered by performing the Legendre transform a second time:
\begin{align}
\label{R:Legendre:2}
f_k(\bB_k) &= \sup_{\widetilde\bY_k}\Bigl\{\langle\bB_k,-\widetilde\bY_k\widetilde\bY_k^\hh\rangle-f^{*}_k(-\widetilde\bY_k\widetilde\bY_k^\hh)\Bigr\},
\end{align}
where the supremum is reparameterized by $\widetilde\bY_k$ through \eqref{square factorization}.

Recall that the square factorization in \eqref{square factorization} is nonunique. If $\widetilde\bY_k$ satisfies \eqref{square factorization}, then so does $\widetilde\bY_k\bW$ for any unitary matrix $\bW$. We exploit this degree of freedom to choose $\widetilde\bY_k$ such that
\begin{equation}
\label{polar}
\bV^\hh_k\bG^\hh_{k,\ell_k}\widetilde\bY_k\succeq\bm0.
\end{equation}
By the polar decomposition, such a choice always exists. Under this choice, $\bV^\hh_k\bG^\hh_{k,\ell_k}\widetilde\bY_k$ is Hermitian and coincides with $\bM_k$ in \eqref{M_k}, so the eigendecomposition \eqref{M_k eigendecomposition} applies to it, i.e.,
\begin{align}
\label{VGY eigendecomposition}
\bV^\hh_k\bG^\hh_{k,\ell_k}\widetilde\bY_k = \bM_k = \bU_k
\begin{bmatrix}
    \lambda_{k1} & & \\
    & \ddots & \\
    & & \lambda_{kr}
\end{bmatrix}\bU^\hh_k.
\end{align}
Using \eqref{VGY eigendecomposition}, the Legendre transform \eqref{f*_k} can be simplified into
\begin{align}
f^{*}_k(-\widetilde\bY_k\widetilde\bY_k^\hh)
&=-\phi(\bM_k)+\operatorname{Tr}(\bM_k^2) - r\notag\\
&=-\phi(\bM_k)+\operatorname{Tr}(\widetilde\bY^\hh_k\bA_k\widetilde\bY_k) - r,
\label{minus dual function}
\end{align}
where the spectral function $\phi(\cdot)$ is defined in \eqref{phi}.

Finally, substituting \eqref{minus dual function} into \eqref{R:Legendre:2} reformulates the beamforming problem \eqref{orig prob} as
\begin{subequations}
\label{Legendre prob}
\begin{align}
\underset{\{\bV_k,\widetilde\bY_k\}}{\text{maximize}} &\quad \sum^K_{k=1}w_k\Bigl[\phi(\bM_k)-\operatorname{Tr}\bigl(\widetilde\bY^\hh_k\bE_k\widetilde\bY_k\bigr)+r\Bigr]\label{Legendre prob:obj}\\
\text{subject to}&\quad \sum_{k\in\mathcal K_\ell}\|\bV_k\|^2_{\mathrm F}\le P,\quad\forall \ell=1,\ldots,L\\
&\quad\;\widetilde\bY_k\in\mathbb C^{r\times r},\;\;\forall k=1,\ldots,K\\
&\quad\;\bV^\hh_k\bG^\hh_{k,\ell_k}\widetilde\bY_k\succeq\bm0,\;\;\forall k=1,\ldots,K.
\label{additional constraint}
\end{align}
\end{subequations}
Here, the additional constraint \eqref{additional constraint} reflects the particular choice of $\widetilde\bY_k$ in \eqref{polar}. Although this constraint does not appear in \eqref{simplified prob:5}, it is satisfied automatically by the optimal update of $\{\bY_k\}$ in \eqref{enhanced FP:Y} for fixed $\{\bV_k\}$. Thus, an optimal solution of \eqref{simplified prob:5} can always be chosen to satisfy \eqref{additional constraint}. The Legendre-transform reformulation \eqref{Legendre prob} is therefore equivalent to the FP reformulation \eqref{simplified prob:5}.

\section{Numerical Examples}

We compare the conventional FP method for beamforming \cite{shen2018fractional1} with the proposed enhanced FP method (Algorithm \ref{alg:enhanced FP}) for a downlink multicell MIMO system. Following the propagation model in \cite{shen2018fractional1}, we consider seven hexagonal cells wrapped around with an inter-site distance of 800 m. Each BS serves five users. Users are independently and uniformly distributed within their associated cells. The distance-dependent pathloss is modeled as $128.1+37.6\log_{10}\delta+\tau$ dB, where $\delta$ is the BS-to-user distance in km, and $\tau$ is a zero-mean Gaussian shadowing variable with a standard deviation of $8$ dB. The background noise power is $-100$ dBm. The system bandwidth is $10$ MHz. All user weights are set to one. The beamforming matrix for each user is initialized randomly, with power equally allocated across users and streams so that every BS operates at its full power budget.

Fig.~\ref{fig:different d} compares the sum-rate performance of the two beamforming methods for $r=2$ and $d\in\{4,32,128\}$. With four transmit antennas, the two methods achieve nearly identical rates. The advantage of the enhanced FP becomes more apparent as $d$ grows. For $d=32$, the enhanced FP converges to a slightly higher rate in fewer iterations. The difference is most pronounced at $d=128$. Note that the enhanced FP reaches its plateau within approximately ten iterations, whereas the conventional FP continues to improve gradually over the entire displayed range of iterations.

\section{Conclusion}
This paper proposes an enhanced FP method for multicell MIMO beamforming. The central idea is to optimize the Lagrangian-dual-transform auxiliary variables $\{\bm\Gamma_k\}$ jointly with either the beamforming variables $\{\bV_k\}$ or the quadratic-transform auxiliary variables $\{\bY_k\}$ in closed form. The enhanced FP can be recognized as an iteration between $\{\bV_k\}$ and $\{\bY_k\}$ alone after simplification. Furthermore, the enhanced FP can be rederived from the Legendre transform; this interpretation identifies the auxiliary variables $\bY_k$ as the square root of the negative conjugate variable, and establishes the surrogate tightness of the enhanced FP.

\section*{Acknowledgment}
The author thanks Prof. Wei Yu for helpful discussions.

\bibliographystyle{IEEEtran}
\bibliography{IEEEabrv,refs}

\end{document}